\documentclass{article}
\usepackage[T1]{fontenc}
\usepackage{spconf}
\usepackage{bm}
\usepackage{enumitem}
\usepackage{float}
\usepackage{url}
\usepackage{multirow}
\usepackage{subcaption}
\usepackage{cite}
\usepackage{amsmath,amssymb,amsfonts}
\usepackage{graphicx}
\usepackage{textcomp}
\usepackage[table]{xcolor}
\usepackage{booktabs}
\usepackage{adjustbox}
\usepackage{hyperref}
\usepackage{comment}
\usepackage{algorithm}
\usepackage{algpseudocode} 
\usepackage[font=footnotesize,skip=2pt]{caption}
\usepackage{bbm}
\usepackage{footmisc}
\usepackage{endnotes}
\let\footnote=\endnote

\makeatletter
\newcommand{\StatePar}[1]{%
  \State\parbox[t]{\dimexpr\linewidth-\ALG@thistlm}{\strut #1\strut}%
}
\makeatother

\makeatletter
\renewcommand{\paragraph}{\@startsection{paragraph}{4}{\z@}%
  {0.75ex \@plus 0.5ex \@minus 0.2ex}
  {-1em}
  {\normalfont\normalsize\bfseries}}
\makeatother
\makeatletter
\renewcommand{\ALG@beginalgorithmic}{\small} 
\makeatother

\algrenewcommand\algorithmicrequire{\textbf{Input:}}
\algrenewcommand\algorithmicensure{\textbf{Output:}}
\algrenewcommand\algorithmiccomment[1]{\hfill\(\triangleright\) #1}
\makeatletter
\g@addto@macro\normalsize{%
  \setlength\abovedisplayskip{3pt}%
  \setlength\belowdisplayskip{3pt}%
  \setlength\abovedisplayshortskip{1pt}%
  \setlength\belowdisplayshortskip{1pt}%
}
\makeatother

\makeatletter
\renewcommand{\section}{\@startsection{section}{1}{\z@}%
  {1.5ex}
  {1ex}
  {\normalfont\normalsize\bfseries}} 
\makeatother


\title{Who Speaks, How They Feel, and What Lies Between: TriAD for Speaker--Emotion Disentanglement}
\name{
\begin{tabular}{c}
Shi Quan Marcus Foo$^{1}$ \qquad Vi Shean Lim$^{1}$  \\
Pai Chet Ng$^{1}$ \qquad Xiaoxiao Miao$^{2}$ \qquad Ian McLoughlin$^{1}$
\end{tabular}
}
\address{
$^{1}$Infocomm Technology Cluster, Singapore Institute of Technology, Singapore \\
$^{2}$Div. of Natural and Applied Sciences, Duke Kunshan University, China \\
}

\begin{document}
\ninept

\maketitle

\begin{abstract} 
Speaker identity and emotion share acoustic cues, making speaker verification (SV) sensitive to emotional variation and speech emotion recognition (SER) sensitive to speaker variability. Joint learning offers complementary supervision, but does not inherently separate these attributes. We introduce Three-Embedding Adversarial Disentanglement (TriAD), which combines symmetric cross-embedding adversaries with dual cross-nuisance metric learning to specify both what task representations should suppress and what they should preserve. The metric objectives align utterances from the same speaker across emotions and the same emotion across speakers. A residual embedding, coupled with reconstruction and independence regularization, accommodates information beyond the two supervised attributes. We evaluate joint SV--SER under a seven-source, held-out-IEMOCAP protocol with speaker-disjoint partitions and common evaluation probes. Across four frozen SSL backbones, TriAD reduces EER by 2.25--5.04 percentage points, improves UAR by 0.36--6.90 points, and increases joint balanced success rate (JBSR) by 3.32--6.52 points over Joint-MTL, while also improving SV and SER over their respective single-task baselines.
\end{abstract}


\section{Introduction} \label{sec:intro}
Speech interaction involves two linked questions: \emph{who speaks, and how do they feel?} For example, a voice-based customer-service agent could use speaker verification (SV) to verify caller identify and speech emotion recognition (SER) to adapt to the caller's expressed emotion. A change from neutral to angry speech should not change a caller's identity, and emotion predictions must generalize to all callers. Such requirements are challenging because identity and emotion share acoustic cues, and emotional mismatch can degrade SV~\cite{9054317,george2024review}. Joint learning can provide complementary supervision for separating speaker and emotional variation, but must preserve both tasks' discriminative power while controlling cross-task leakage.

Self-supervised learning (SSL) provides a rich starting representation. wav2vec~2.0 learns through masked contrastive prediction~\cite{baevski2020wav2vec}; HuBERT predicts clustered hidden-unit targets~\cite{9585401}; WavLM combines masked prediction with denoising~\cite{9814838}; and WavJEPA predicts semantic representations directly from raw waveforms~\cite{yuksel2025wavjepa}. These general-purpose objectives do not explicitly partition speaker and emotion information. Their representations may also retain linguistic content, recording conditions, and background variation do not uniquely assign to either task. Variation can act as a nuisance, but information outside task labels is not necessarily noise. This motivates the third question, \emph{what lies between}: can joint SV--SER preserve useful task cues while accommodating the remaining structure of the SSL representation?

Existing approaches address different parts of this. Prior adversarial SER work reduces unwanted speaker or corpus predictability but primarily targets emotion recognition~\cite{parry22_interspeech,kasun22_interspeech}. More recently, EX-Vector combines emotion-domain adversarial adaptation with feature cross-mapping and attentive speaker-identity compensation~\cite{10879332}. EmoSpeechAuth fuses pretrained speaker and emotion embeddings through cross-attention~\cite{goebiowska25_interspeech}. Both primarily target speaker recognition, rather than jointly optimizing SV and SER. HCLD uses HuBERT features and instance-level, supervised, and label-based contrastive objectives to decouple speaker and emotion representations~\cite{10889881}. Although it explicitly addresses task interference, its two-task representation design lacks a dedicated residual pathway for reconstructing the input representation. These approaches leave room for a framework that combines bidirectional nuisance suppression, explicit cross-nuisance relationships, and representation of information beyond the two task labels.

Motivated by this, we introduce \emph{Three-Embedding Adversarial Disentanglement} (TriAD). Given a standard frozen SSL vector $u$, TriAD learns speaker, emotion, and residual embeddings. 
Symmetric cross-embedding adversaries discourage predictability between tasks while
complementary dual cross-nuisance metric objectives structure retained information using same-speaker, different-emotion positives and same-emotion, different-speaker positives, using supervised contrastive learning~\cite{khosla2020supervised}. A residual embedding encodes remaining useful information. 
Reconstruction 
encourages overall embedding consistency while
 an independence regularizer discourages cross-embedding covariance. These objectives address what each task representation should preserve and should suppress. 

\noindent
\textbf{Contributions:}
(i) We introduce a three-factor joint SV--SER symmetric adversarial suppression framework, dual cross-nuisance metric learning, and residual reconstruction; (ii) A harmonized four-emotion, seven-source protocol with speaker-disjoint training/development partitions, held-out IEMOCAP testing, neutral enrollment, and common SV/SER probes with within-corpus genuine and impostor claims; and (iii) evaluate four SSL backbones against single-task, Joint-MTL, and SOTA baselines using EER, UAR, JBSR, and individual and grouped ablations. TriAD improves bootstrap mean JBSR over Joint-MTL by 3.32--6.52 percentage points across the four backbones.

\begin{figure*}[t!]
    \centering
    \includegraphics[width=.90\textwidth]{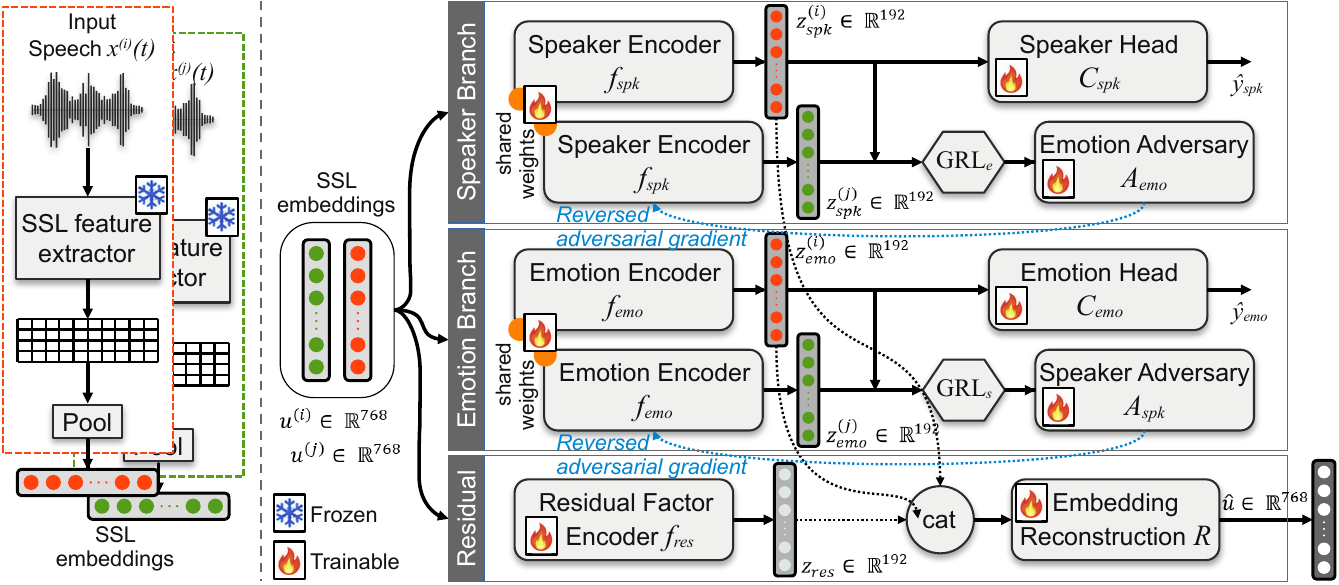}
    \caption{Overview of TriAD: learning \emph{who speaks}, \emph{how they feel}, and \emph{what lies between}. Adversarial and metric objectives shape speaker and emotion embeddings for joint SV--SER, while a complementary residual embedding supports reconstruction of the frozen SSL representation.}
    \label{fig:triad}
    \vspace{-0.2cm}
\end{figure*}

\section{Methodology} \label{sec: method}
\subsection{Problem Formulation} \label{sec:problem}
Let $\mathcal{D}=\{(x^{(i)},y_{\mathrm{spk}}^{(i)},
y_{\mathrm{emo}}^{(i)})\}_{i=1}^{N}$ denote the training set,
where $y_{\mathrm{spk}}^{(i)}\in\{1,\ldots,C_s\}$ identifies
one of $C_s$ training speakers and
$y_{\mathrm{emo}}^{(i)}\in\mathcal{Y}_{\mathrm{emo}}$.
We use $\mathcal{Y}_{\mathrm{emo}}=\{N,H,S,A\}$ emotion classes, i.e.,
neutral, happy, sad, and angry.
A frozen SSL backbone $E_k$ produces the mean-pooled vector
$u_0^{(i)}\in\mathbb{R}^{d_u}$, with $d_u=768$.
We standardize it elementwise as
$u^{(i)}=(u_0^{(i)}-\mu_{\mathrm{train}})
 /(\sigma_{\mathrm{train}}+\epsilon)$,
using only source-training statistics.

Joint SV--SER requires verifying a probe's claimed identity
against an enrollment template while predicting the probe's
emotion. A joint decision succeeds when both predictions
are correct.
Our goal is to learn a speaker embedding $z_{\mathrm{spk}}$
that supports verification across emotions, including for
unseen speakers, and an emotion embedding $z_{\mathrm{emo}}$
that supports recognition across speakers.
TriAD additionally introduces a residual embedding
$z_{\mathrm{res}}$ to accommodate variation beyond the two
supervised attributes.

\subsection{The Proposed TriAD framework}
As shown in Fig.~\ref{fig:triad}, TriAD maps the standardized
SSL vector $u$ into speaker, emotion, and residual embeddings
using three separately parameterized encoders.
The speaker encoder uses a $768\!\to\!384\!\to\!768$ MLP,
while the emotion and residual encoders each use a
$768\!\to\!384\!\to\!192$ MLP, with layer normalization,
GELU activations, and dropout after the first layer.
Each encoder shares its weights across utterances.
Symmetric cross-embedding adversaries discourage emotion
predictability from the speaker embedding and speaker
predictability from the emotion embedding.
Complementary metric objectives preserve speaker similarity
across emotions and emotion similarity across speakers.
The residual branch supports reconstruction of the SSL
vector, while cross-covariance regularization discourages
redundancy between embeddings.

\begin{figure*}[t]
\centering
\includegraphics[width=.80\textwidth]{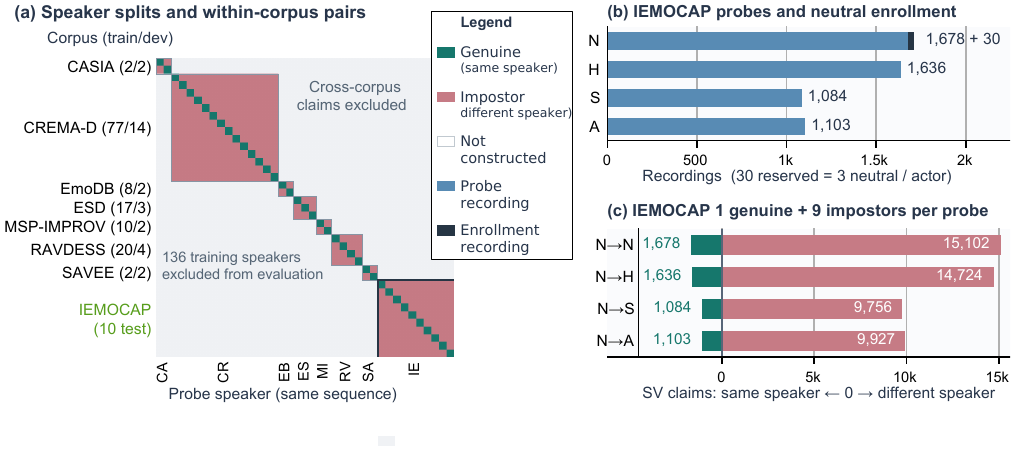}
\vspace{-0.5cm}
\caption{(a) Within-corpus enrollment-probe pairs 
with training speakers excluded from the matrix.
(b) IEMOCAP totals 5,501 shared SV/SER probes.
(c) Each probe yields one genuine and nine impostor claims,
with arrows indicating
enrollment-to-probe emotion.}
\label{fig:protocol}
\vspace{-0.2cm}
\end{figure*}

\noindent
\textbf{Speaker Branch. }
The speaker encoder produces
$z_{\mathrm{spk}}^{(i)}=f_{\mathrm{spk}}(u^{(i)})
\in\mathbb{R}^{768}$.
A cosine classifier supplies speaker supervision:
\begin{equation}
\mathcal{L}_{\mathrm{spk}}
=
-\frac{1}{B}\sum_{i=1}^{B}
\log p_{\mathrm{spk}}^{(i)}
\bigl(y_{\mathrm{spk}}^{(i)}\bigr).
\label{eq:speaker_classification}
\end{equation}
For utterance $i$ from corpus $d_i$,
$p_{\mathrm{spk}}^{(i)}
=\operatorname{softmax}_{\mathcal{C}_{d_i}}(\ell^{(i)})$,
where $\mathcal{C}_{d_i}$ contains the training speakers
from that corpus.
The logits are
$\ell_c^{(i)}
=20\cos(z_{\mathrm{spk}}^{(i)},v_c)
-2\mathbf{1}[c=y_{\mathrm{spk}}^{(i)}]$,
with learned class vector $v_c$.
To preserve identity across emotions, the speaker metric
uses positives
$\mathcal{P}_i^{\mathrm{spk}}
=\{j\ne i:y_{\mathrm{spk}}^{(j)}=y_{\mathrm{spk}}^{(i)},
y_{\mathrm{emo}}^{(j)}\ne y_{\mathrm{emo}}^{(i)}\}$.
Negatives $\mathcal{N}_i^{\mathrm{spk}}$ are different
speakers within the anchor's corpus.
For either branch $b\in\{\mathrm{spk},\mathrm{emo}\}$,
define $\bar z_b^{(i)}=z_b^{(i)}/\|z_b^{(i)}\|_2$
and $\mathcal{A}_i^b=\mathcal{P}_i^b\cup\mathcal{N}_i^b$.
The supervised contrastive loss~\cite{khosla2020supervised} $\mathcal{L}_{\mathrm{metric}}^b$ is
\begin{equation}
\begin{aligned}
    &-\frac{1}{|\mathcal{I}_b|}
    \sum_{i\in\mathcal{I}_b}
    \frac{1}{|\mathcal{P}_i^b|}
    \sum_{p\in\mathcal{P}_i^b}
    \log
    \frac{
    \exp\!\left((\bar z_b^{(i)})^\top
    \bar z_b^{(p)}/\tau_m\right)
    }{
    \sum_{a\in\mathcal{A}_i^b}
    \exp\!\left((\bar z_b^{(i)})^\top
    \bar z_b^{(a)}/\tau_m\right)
    }.
\end{aligned}
\label{eq:cross_nuisance_metric}
\end{equation}
$\tau_m$ is the temperature and $\mathcal{I}_b$
are minibatch anchors with at least one valid positive.
An emotion adversary complements $\mathcal{L}_{\mathrm{metric}}^b$
to discourage emotion predictability:
\begin{equation}
\mathcal{L}_{\mathrm{adv}}^{\mathrm{emo}}
=
\mathrm{CE}\!\left(
A_{\mathrm{emo}}\!\left(
\mathrm{GRL}_e(z_{\mathrm{spk}};\lambda_e)
\right),y_{\mathrm{emo}}
\right).
\label{eq:emotion_adversary}
\end{equation}
The adversary learns to predict emotion, while the GRL
preserves its input in the forward pass and multiplies
its gradient to the speaker encoder by $-\lambda_e$.
At inference, normalized enrollment embeddings are
averaged and renormalized into a speaker template.
A probe is accepted when its cosine similarity to the
template is at least the pooled source-development
EER threshold $\theta_{\mathrm{dev}}$.

\noindent
\textbf{Emotion Branch.}
The emotion embedding is extracted as 
$z_{\mathrm{emo}}^{(i)}=f_{\mathrm{emo}}(u^{(i)})
\in\mathbb{R}^{192}$, in which its class probabilities is
$p_{\mathrm{emo}}^{(i)}
=\operatorname{softmax}(C_{\mathrm{emo}}(z_{\mathrm{emo}}^{(i)}))$.
We use class-weighted cross-entropy with label smoothing as follows:
\begin{equation}
\mathcal{L}_{\mathrm{emo}}
=
-\frac{
\sum_{i=1}^{B}
\sum_{c\in\mathcal{Y}_{\mathrm{emo}}}
\omega_c q_c^{(i)}\log p_{\mathrm{emo}}^{(i)}(c)
}{
\sum_{i=1}^{B}\omega_{y_{\mathrm{emo}}^{(i)}}
},
\label{eq:emotion_classification}
\end{equation}
where $\omega_c=N/(C_eN_c)$ accounts for class imbalance,
and $N_c$ is the training count for emotion $c$.
The smoothed target is
$q_c^{(i)}=(1-\eta)\mathbf{1}[c=y_{\mathrm{emo}}^{(i)}]
+\eta/C_e$, with $\eta=0.05$.

To preserve emotion similarity across speakers,
$\mathcal{L}_{\mathrm{metric}}^{\mathrm{emo}}$
uses Eq.~\eqref{eq:cross_nuisance_metric} with positives
$\mathcal{P}_i^{\mathrm{emo}}
=\{j\ne i:y_{\mathrm{emo}}^{(j)}=y_{\mathrm{emo}}^{(i)},
y_{\mathrm{spk}}^{(j)}\ne y_{\mathrm{spk}}^{(i)}\}$
and negatives comprising utterances with different emotions.

A speaker adversary discourages speaker predictability:
\begin{equation}
\mathcal{L}_{\mathrm{adv}}^{\mathrm{spk}}
=
\mathrm{CE}\!\left(
A_{\mathrm{spk}}\!\left(
\mathrm{GRL}_s(z_{\mathrm{emo}};\lambda_s)
\right),y_{\mathrm{spk}}
\right).
\label{eq:speaker_adversary}
\end{equation}
The adversary learns training-speaker identity, while
the GRL multiplies its gradient to the emotion encoder
by $-\lambda_s$.
At inference, the emotion head predicts the class
with the highest logit.

\noindent
\textbf{Residual Branch. }
The residual encoder is tasked to extract
$z_{\mathrm{res}}^{(i)}=f_{\mathrm{res}}(u^{(i)})
\in\mathbb{R}^{192}$, capturing variation
beyond the two supervised attributes.
A decoder $R$ with dimensions
$1152\!\to\!384\!\to\!768$ and a linear output reconstructs
the standardized SSL vector as
$\hat u^{(i)}=R([\operatorname{sg}(z_{\mathrm{spk}}^{(i)});
\operatorname{sg}(z_{\mathrm{emo}}^{(i)});
z_{\mathrm{res}}^{(i)}])$,
where $\operatorname{sg}$ denotes stop-gradient.
The reconstruction loss is
\begin{equation}
\mathcal{L}_{\mathrm{rec}}
=
\frac{1}{Bd_u}\sum_{i=1}^{B}
\left\|u^{(i)}-\hat u^{(i)}\right\|_2^2.
\label{eq:reconstruction}
\end{equation}
Its gradients update the residual encoder and decoder,
while the speaker and emotion embeddings supply
detached reconstruction inputs.
To discourage redundancy, we regularize cross-covariance
between the three embeddings.
Let $Z_a\in\mathbb{R}^{B\times d_a}$ contain the minibatch
embeddings for branch $a$, and let $\widetilde Z_a$
denote their dimension-wise centered values divided
by the square root of their minibatch variance plus
$\epsilon_{\mathrm{ind}}=10^{-4}$.
With
$C_{ab}=\widetilde Z_a^\top\widetilde Z_b/(B-1)$,
the independence regularizer is
\begin{equation}
\mathcal{L}_{\mathrm{ind}}
=
\frac{1}{|\mathcal{Q}|}
\sum_{(a,b)\in\mathcal{Q}}
\frac{\|C_{ab}\|_F^2}{d_a d_b},
\label{eq:independence}
\end{equation}
where
$\mathcal{Q}=\{(\mathrm{spk},\mathrm{emo}),
(\mathrm{spk},\mathrm{res}),(\mathrm{emo},\mathrm{res})\}$.
This loss updates all participating encoders and
discourages linear dependence, without guaranteeing
statistical independence.

\noindent
\textbf{Overall Objective.}
The overall training loss can be described as:
%
%
%
\begin{equation}
\begin{aligned}
\mathcal{L}_{\mathrm{TriAD}}
={}
\underbrace{
\mathcal{L}_{\mathrm{spk}}+\alpha\mathcal{L}_{\mathrm{emo}}
}_{\text{task supervision}}
+
\underbrace{
\mathcal{L}_{\mathrm{adv}}^{\mathrm{emo}}
+\mathcal{L}_{\mathrm{adv}}^{\mathrm{spk}}
}_{\text{nuisance suppression}} &{}
\\
+
\underbrace{
w_s\mathcal{L}_{\mathrm{metric}}^{\mathrm{spk}}
+w_e\mathcal{L}_{\mathrm{metric}}^{\mathrm{emo}}
}_{\text{cross-nuisance consistency}}
+
\underbrace{
\beta\mathcal{L}_{\mathrm{rec}}
}_{\text{residual reconstruction}}
+
\underbrace{
\gamma\mathcal{L}_{\mathrm{ind}}
}_{\text{factor decorrelation}}.&{}
\end{aligned}
\label{eq:overall_objective}
\end{equation}
These losses specify what the task embeddings
should preserve, what they should suppress, and how remaining
information can support reconstruction.
Specifically, task supervision preserves speaker and emotion
discriminability.
The metric losses align the same speaker across emotions
and the same emotion across speakers, while the adversaries
discourage the opposite attribute from being predictable
in each task embedding.
Reconstruction trains the residual branch to complement
the detached task embeddings in recovering the SSL input;
decorrelation discourages redundant information across factors.
We use $\alpha=1$, $w_s=0.5$, $w_e=0.1$,
$\beta=0.1$, $\gamma=0.01$, and $\tau_m=0.1$.
Both GRL coefficients are zero for the first five epochs,
then fixed at $0.1$ for WavLM, HuBERT, and WavJEPA,
and $0.02$ for wav2vec~2.0.
Each minibatch first updates the adversaries using detached
embeddings, then freezes their parameters while updating
the encoders, task heads, and decoder.
Adversarial losses enter with positive signs because
the GRLs reverse their gradients to the task encoders.


\section{Experiments} \label{sec:exp}
\begin{table*}[t]
\centering
\caption{
Held-out IEMOCAP bootstrap means (\%)
$\pm$ std. dev. over 2,000 speaker-cluster
bootstrap replicates.  JBSR EER thresholds are development-selected.
}
\label{tab:backbone_comparison}
\setlength{\tabcolsep}{4pt}
\renewcommand{\arraystretch}{1.15}
\resizebox{\textwidth}{!}{%
\begin{tabular}{l*{4}{ccc}}
\toprule
& \multicolumn{3}{c}{WavLM}
& \multicolumn{3}{c}{HuBERT}
& \multicolumn{3}{c}{WavJEPA}
& \multicolumn{3}{c}{wav2vec 2.0} \\
\cmidrule(lr){2-4}
\cmidrule(lr){5-7}
\cmidrule(lr){8-10}
\cmidrule(lr){11-13}
Method
& EER$\downarrow$ & UAR$\uparrow$ & JBSR$\uparrow$
& EER$\downarrow$ & UAR$\uparrow$ & JBSR$\uparrow$
& EER$\downarrow$ & UAR$\uparrow$ & JBSR$\uparrow$
& EER$\downarrow$ & UAR$\uparrow$ & JBSR$\uparrow$ \\
\midrule

SSL-SV
& $31.90 \pm 2.98$ & -- & --
& $31.54 \pm 2.92$ & -- & --
& $32.98 \pm 3.27$ & -- & --
& $38.16 \pm 3.31$ & -- & -- \\

SSL-SER
& -- & $57.01 \pm 1.00$ & --
& -- & $55.18 \pm 1.43$ & --
& -- & $53.38 \pm 1.59$ & --
& -- & $39.81 \pm 1.27$ & -- \\

Joint-MTL
& $30.63 \pm 3.00$ & $51.94 \pm 1.34$ & $31.54 \pm 1.18$
& $31.93 \pm 3.19$ & $50.06 \pm 1.71$ & $31.32 \pm 1.31$
& $30.69 \pm 2.74$ & $55.87 \pm 1.44$ & $36.19 \pm 0.89$
& $38.58 \pm 3.74$ & $45.21 \pm 1.48$ & $26.09 \pm 1.31$ \\

TriAD (ours)
& $\mathbf{28.38 \pm 2.91}$
& $\mathbf{58.84 \pm 0.85}$
& $\mathbf{36.44 \pm 1.19}$
& $\mathbf{27.07 \pm 2.93}$
& $\mathbf{56.81 \pm 1.28}$
& $\mathbf{37.84 \pm 1.23}$
& $\mathbf{28.07 \pm 3.32}$
& $\mathbf{56.23 \pm 0.99}$
& $\mathbf{39.51 \pm 0.85}$
& $\mathbf{33.54 \pm 3.83}$
& $\mathbf{46.80 \pm 1.47}$
& $\mathbf{29.76 \pm 1.04}$ \\

\bottomrule
\end{tabular}%
}
\vspace{-0.2cm}
\end{table*}
\begin{table}[t]
\centering
\small
\caption{
Comparison with SOTA held-out IEMOCAP bootstrap means (\%) $\pm$ standard deviation
over 2k speaker-cluster bootstrap replicates for
single-seed trained models.
TriAD uses HuBERT, selected by source-development JBSR.
JBSR EER thresholds are development-selected.
}
\label{tab:literature_comparison}
\setlength{\tabcolsep}{4pt}
\renewcommand{\arraystretch}{1.15}
\resizebox{.85\columnwidth}{!}{%
\begin{tabular}{lccc}
\toprule
Method
& EER$\downarrow$
& UAR$\uparrow$
& JBSR$\uparrow$ \\
\midrule

EX-vector~\cite{10879332}
& $28.75 \pm 3.38$
& $46.04 \pm 1.15$
& $31.95 \pm 1.29$ \\

EmoSpeechAuth~\cite{goebiowska25_interspeech}$^{\dagger}$
& $39.73 \pm 4.21$
& $49.31 \pm 1.49$
& $28.91 \pm 1.30$ \\

HCLD-CNN~\cite{10889881}$^{\ddagger}$
& $27.53 \pm 2.97$
& $56.63 \pm 0.98$
& $\mathbf{38.66 \pm 1.66}$ \\

\midrule
TriAD (ours)
& $\mathbf{27.07 \pm 2.93}$
& $\mathbf{56.81 \pm 1.28}$
& $37.84 \pm 1.23$ \\

\bottomrule
\end{tabular}}

\begin{minipage}{\columnwidth}
\tiny
$^{\dagger}$Adapted with an SER head; its emotion2vec
pretraining included IEMOCAP audio, so this is a
qualified secondary comparison.
$^{\ddagger}$Documented reimplementation using full
HuBERT frame sequences and training-only normalization;
\end{minipage}
\end{table}

\begin{table}[t]
    \centering
    \caption{TriAD ablations on held-out IEMOCAP. 
    JBSR (\%, $\uparrow$) uses source-development-selected checkpoints and thresholds and one training seed.
    }
    \label{tab:refinement}
    \footnotesize
    \setlength{\tabcolsep}{3pt}
    \resizebox{\columnwidth}{!}{%
    \begin{tabular}{@{}lrrrr@{}}
        \toprule
        Configuration & WavLM & HuBERT & WavJEPA & wav2vec2 \\
        \midrule
        \rowcolor{gray!15}
        \textbf{Full TriAD}
             & $36.44\pm1.19$ & $37.84\pm1.23$
                & $39.51\pm0.85$ & $29.76\pm1.04$ \\
        \midrule
        \multicolumn{5}{@{}l}{\textit{Adversarial objectives}} \\
        \rowcolor{gray!15}
        w/o both adversaries
            & $34.74\pm1.45$ & $36.44\pm1.48$
            & $39.11\pm0.79$ & $28.69\pm1.33$ \\
        \quad w/o emotion adversary
            & $35.99\pm1.69$ & $\underline{39.43}\pm1.31$
            & $\underline{39.63}\pm0.69$ & $27.64\pm1.03$ \\
        \quad w/o speaker adversary
            & $\underline{37.11}\pm1.42$ & $38.23\pm1.16$
            & $37.66\pm0.95$ & $29.78\pm1.20$ \\
        \midrule
        \multicolumn{5}{@{}l}{\textit{Residual factor and auxiliary losses}} \\
        \rowcolor{gray!15}
        w/o residual + reconstruction
            & $34.07\pm0.98$ & $33.18\pm1.46$
            & $38.97\pm0.65$ & $29.57\pm1.31$ \\
        \quad w/o residual factor
            & $36.63\pm0.89$ & $37.33\pm1.40$
            & $39.36\pm0.77$ & $29.20\pm1.62$ \\
        \quad w/o reconstruction
            & $36.26\pm1.69$ & $38.21\pm1.37$
            & $38.91\pm0.66$ & $\underline{30.40}\pm1.33$ \\
        \bottomrule
    \end{tabular}}
    \begin{minipage}{\columnwidth}
\tiny \centering
Gray rows highlight the full model and grouped removals;
underlining denotes the best result per backbone.
\end{minipage}
\end{table}

\noindent\textbf{Data and Trial Construction.}
Training uses source corpora: CASIA~\cite{tao2005expressive}, CREMA-D~\cite{6849440}, EmoDB~\cite{burkhardt2005database}, ESD~\cite{9413391}, MSP-IMPROV~\cite{7374697}, RAVDESS~\cite{livingstone2018ryerson}, and SAVEE~\cite{haq2008audio}. 
IEMOCAP~\cite{busso2008iemocap} is held out for testing (cf. Fig.~\ref{fig:protocol}).
We retain neutral, happy, sad, and angry speech,
mapping IEMOCAP excited to happy and excluding
frustrated, RAVDESS calm, and other labels.
Within each source corpus, we split whole speakers,
reserving 15\%, rounded up, with at least two speakers per partition.
for development, yielding 32,249/6,577 train/development utterances from 136/29 disjoint speakers.
For evaluation, three neutral recordings per speaker
form a reference template by averaging normalized
speaker embeddings.
Every remaining utterance is a probe, scored against all templates within its corpus.
`Genuine' indicated that speaker identities match
and `Impostor' is when they do not, irrespective of emotion.
The ten IEMOCAP speakers therefore provide 30 enrollment
recordings and 5,501 shared SV/SER probes, yielding
5,501 genuine and 49,509 impostor claims.
This protocol tests neutral-to-neutral and
neutral-to-emotional verification on unseen speakers
under corpus shift. 

\noindent\textbf{Evaluation Metrics.}
Our primary task metrics are SV equal-error rate (EER) and SER unweighted average recall (UAR). 
For probe $p$, let $c_p$ indicate correct emotion prediction, $a_p$ indicate genuine-claim acceptance, and $b_p$ denote the fraction of impostor claims rejected at threshold $\tau$.
With $\mathcal{M}$ denoting an equal-weight mean of the within-speaker/emotion-cell means, joint target, non-target, and balanced success rates are
\begin{equation}
\begin{aligned}
\mathrm{JTSR}&=\mathcal{M}[c_pa_p],\quad
\mathrm{JNSR}=\mathcal{M}[c_pb_p],\\
\mathrm{JBSR}&=\tfrac12(\mathrm{JTSR}+\mathrm{JNSR}).
\end{aligned}
\label{eq:joint-metrics}
\end{equation}
JBSR balances genuine and impostor success despite their unequal trial counts and measures joint decisions, rather than multiplying marginal task scores.

\noindent\textbf{Backbones and Baselines.}
We used frozen 
WavLM Base+~\cite{9814838}\footnote{\url{https://github.com/microsoft/unilm/tree/master/wavlm}}, 
HuBERT Base~\cite{9585401}\footnote{\url{https://github.com/facebookresearch/fairseq/tree/main/examples/hubert}}, 
WavJEPA Base~\cite{yuksel2025wavjepa}\footnote{\url{https://github.com/labhamlet/wavjepa}}, 
and wav2vec~2.0~\cite{baevski2020wav2vec}\footnote{\url{https://github.com/facebookresearch/fairseq/tree/main/examples/wav2vec}}, 
each mean-pooled to a 768-dimensional utterance vector and standardized using training statistics.
SSL-SV and SSL-SER train only the corresponding downstream encoder and classifier, assessing each task independently.
Joint-MTL trains both supervised branches on the same frozen inputs, providing a dual-task reference without adversaries, metric losses, residual reconstruction, or decorrelation.
We additionally evaluate three adapted baselines.
EX-Vector~\cite{10879332}, trained from scratch on
40-bin log-mel features with speaker and emotion classification heads sharing its 512-dimensional embedding.
EmoSpeechAuth~\cite{goebiowska25_interspeech} fuses frozen
ECAPA2 speaker and emotion2vec emotion representations through cross-attention. We add speaker and emotion classification heads for joint evaluation.
Its emotion2vec pretraining included IEMOCAP audio, so we
treat it as a qualified secondary comparison.
HCLD-CNN~\cite{10889881} is a re-implementation
of the CNN variant, using full HuBERT frame sequences,
training-only normalization, and instance-level, supervised,
and label-based contrastive objectives.
All methods share data partitions, enrollment
templates, probes, trials, and metrics.

\section{Results and Discussions}

\noindent\textbf{Comparison Across SSL Backbones}
Table~\ref{tab:backbone_comparison} compares TriAD with SSL-SV, SSL-SER, and Joint-MTL across four SSL backbones on held-out IEMOCAP. TriAD achieves the lowest bootstrap mean EER and the highest bootstrap mean UAR and JBSR for every backbone among the evaluated methods. Relative to Joint-MTL, it reduces EER by 2.25--5.04 percentage points (pp), improves UAR by 0.36--6.90\,pp, and increases JBSR by 3.32--6.52\,pp. Compared with the single-task baselines, TriAD reduces EER by 3.52--4.91\,pp over SSL-SV and improves UAR by 1.63--6.99\,pp over SSL-SER. Joint-MTL does not consistently improve emotion recognition: its UAR falls below SSL-SER with both WavLM and HuBERT, whereas TriAD improves the observed means for both tasks across all four backbones. The strongest backbone depends on the evaluation objective: HuBERT yields the lowest EER ($27.07 \pm 2.93$\%), WavLM achieves the highest UAR ($58.84 \pm 0.85$\%), and WavJEPA provides the highest JBSR ($39.51 \pm 0.85$\%). The largest JBSR improvement over Joint-MTL occurs with HuBERT, increasing from $31.32 \pm 1.31$\% to $37.84 \pm 1.23$\%. 

\noindent\textbf{Comparison with SOTA Baselines.}
Table~\ref{tab:literature_comparison} compares TriAD with EX-vector, EmoSpeechAuth, and HCLD-CNN under the shared downstream evaluation protocol. TriAD achieves the lowest bootstrap mean EER ($27.07 \pm 2.93$\%) and the highest bootstrap mean UAR ($56.81 \pm 1.28$\%) among the evaluated methods. Compared with EX-vector, it reduces EER by 1.68\% and improves UAR and JBSR by 10.77\% and 5.89\%, respectively. TriAD also obtains better reported means than the EmoSpeechAuth adaptation on all three metrics, although that comparison is qualified by differences in input representations and EmoSpeechAuth's exposure to IEMOCAP audio during SSL pretraining. HCLD-CNN is the closest competitor, achieving an EER of $27.53 \pm 2.97$\% and a UAR of $56.63 \pm 0.98$\%. While TriAD has slightly better means for these individual tasks, HCLD-CNN achieves the higher JBSR, $38.66 \pm 1.66$\%, compared with $37.84 \pm 1.23$\% for TriAD. Thus, TriAD provides competitive joint performance but does not outperform HCLD-CNN on every criterion. 
Note that HCLD-CNN processes temporal HuBERT frames, whereas TriAD operates on pooled HuBERT embeddings. 

\noindent\textbf{Ablation study.}
Table~\ref{tab:refinement} examines individual and grouped
component removals. 
Note that TriAD's advantage comes with coupled objectives, so individual removals
provide an incomplete picture of their collective
contribution. 
Removing either adversary alone yields
backbone-dependent effects, whereas removing both reduces
JBSR across all four backbones, by up to 1.71 percentage
points, supporting the contribution
of the adversarial pair. 
Similarly, removing the residual encoder or
reconstruction individually produces mixed results, while
removing them together, lowers JBSR by 0.19--4.66 points.
These findings motivate evaluating
the residual--reconstruction pathway as a coupled design:
the residual encoder supplies an additional factor to the
decoder, while reconstruction provides its information-
preservation objective.

\section{Conclusions} \label{sec:conclusion}
Under the held-out-IEMOCAP protocol, TriAD improves SV and SER over single-task baselines across four SSL backbones and increases JBSR by 3.32--6.52\% over Joint-MTL. The results demonstrate competitive performance against SOTA baselines, while grouped ablations highlight the importance of assessing coupled components rather than assuming independent, additive benefits.
Future work will evaluate additional held-out corpora, explore temporal representations, and investigate threshold transfer to strengthen cross-corpus joint SV--SER performance.

\bibliographystyle{IEEEbib}
\bibliography{refs}
\theendnotes

\end{document}